\documentclass[12pt]{article}

\usepackage{graphicx}
\usepackage{a4}

\usepackage{fancybox}
\usepackage{epsfig}
\usepackage{color}

\usepackage{amsfonts}
\usepackage{mathrsfs}
\usepackage{amssymb}
\usepackage{amsmath}

\usepackage{dcolumn}
\usepackage{bm}

\def\pa{\partial}

\def\be{\beta}
\def\ga{\gamma}

\def\th{\theta}

\def\la{\lambda}

\def\si{\sigma}

\def\Ga{\Gamma}

\def\La{\Lambda}
\def\Si{\Sigma}

\newcommand{\ben}{\begin{equation}}
\newcommand{\een}{\end{equation}}
\newcommand{\bea}{\begin{eqnarray}}
\newcommand{\eea}{\end{eqnarray}}
\newcommand{\ba}{\begin{array}}
\newcommand{\ea}{\end{array}}
\newcommand{\bit}{\begin{itemize}}
\newcommand{\eit}{\end{itemize}}

\newcommand{\vs}[1]{\vspace{#1 mm}}

\newcommand{\dsl}{\pa \kern-0.5em /}

\begin{document}

\topmargin 0pt \oddsidemargin 0mm




\vspace{2mm}

\begin{center}

{\Large \bf Conserved charges for sine-Gordon solitons in Rindler space}

\vs{10}

 {\large Huiquan Li \footnote{E-mail: hli@qzc.edu.cn} and Jianyong Wang \footnote{E-mail: 32040@qzc.edu.cn}}

\vspace{6mm}

{\em

College of Teacher Education, Quzhou University, \\
Quzhou, Zhejiang 324000, China}

\end{center}

\vs{9}

\begin{abstract}

    The effective mass of solitons propagating in inhomogeneous media or non-Minkowskian space is spacetime dependent, which may lead to variable features. As viewed in Rindler wedges, a sine-Gordon (SG) soliton in Minkowski spacetime ``splits'' into two solitons, which first decelerate after emission from the past horizon and then accelerate toward the future horizon. In this work, we construct conserved charges for these solitons in leading orders by fixing the boundary condition. It is shown that the conserved charges in the two Rindler wedges are correlated with each other at each order, constrained by the charges in Minkowski spacetime. The net fluxes of the charges through any point vanish. This means that the charges do not flow through the horizon and are always retained as constant in the wedges as the soliton propages in the full Minkowski spacetime.

\end{abstract}



\tableofcontents

\section{Introduction}
\label{sec:}

Solitons in Minkowski spacetime are characterized by stable shapes and constant velocity. When the spacetime is filled with inhomogeneous media, their effective mass becomes spacetime dependent. For certain mass profiles in the sine-Gordon (SG) theory, the nonlinear equation remains exactly solvable \cite{Kundu:2007jh,2008JNMP...15S.237K,2011InJPh..85..433G,ZHONG2014122,WAZWAZ2019605,Zhong:2020cdu,Yang:2020swq,WAZWAZ2020126529,Alzaleq:2021tub}. The solitons embody a series of variable features. However, when a Lax pair is available, an infinite set of conserved charges can still be constructed \cite{Aguirre:2026jbx}, although their physical meaning may differ from that of the constant-mass SG solitons in Minkowski spacetime. 

A similar situation arises for solitons propagating in curved spacetime \cite{Sinha:1996eq} or more generally non-Minkowskian spacetime. The SG equation in Rindler coordinates can be cast into the same variable-mass form as the SG equation in an inhomogeneous medium, and it is exactly integrable \cite{Li:2026ihw}. Rindler space is the universal near-horizon geometry of non-extreme black holes and covers only a portion of Minkowski spacetime. Viewed from the two Rindler wedges, a soliton propagating in Minkowski spacetime with constant velocity appears to ``split" into two Rindler solitons. Each of them can be interpreted as a soliton incoming from the past horizon, decelerating to a turning point, and then accelerating back toward the future horizon. This makes the Rindler SG model a setting for investigating how soliton degrees of freedom are distributed across a horizon. 

For such solitons with the forth and back motion mode, the net fluxes of the topological charges through a point in Rindler space are thus zero. However, it is not the case for the fluxes of the conserved energy. Unlike the Minkowski solitons, the energy of variable mass SG solitons does not belong to the conserved charges \cite{Aguirre:2026jbx}. Since the integrable SG theory possesses an infinite tower of conserved charges, it is natural to extend the discussion to the more general charges. 

In this work, we construct conserved charges for these solitons by extending the method of \cite{Aguirre:2026jbx}, in which the charges are constructed from Lax pair induced currents. We express the currents in a more general form that allows for a gauge freedom. Conservation of the charges is guaranteed by appropriately fixing the boundary conditions of the gauge parameters. Using these conserved charges, we examine their correlations between the two wedges and their counterparts in Minkowski spacetime. Exploring correlations of quantities between the two Rindler wedges, and their relation to those in Minkowski spacetime, is crucial for understanding the Unruh effect and its implications for black hole physics. Our results therefore provide a useful supplement to the understanding of these effects at the classical and nonlinear level.

This paper is organized as follows. We first present the soliton solutions in Rindler space and summarize the results needed for the subsequent analysis in Section.\ (\ref{sec:RinSG}). In Section.\ (\ref{sec:concharge}), we show how to construct conserved charges and fluxes from the Lax pair in a general framework. The charges are first derived in the right Rindler wedge in Section.\ (\ref{sec:Rwedge}). Based on these results, gauge-dependent and gauge-independent charges and fluxes are calculated in Section.\ (\ref{sec:combination}). The relation of the charges to the left wedge and the Minkowski spacetime is given in Section.\ (\ref{sec:Lwedge}). We conclude in the last section. The charges and fluxes in Minkowski spacetime are rederived in the Appendix using the method adopted in this paper.

\section{SG solitons in Rindler space}
\label{sec:RinSG}

The metric of Rindler space can be expressed as
\begin{equation}
    ds^2=e^{-2\be R}(-d\tau^2+dR^2)=4e^{-2\be(\xi^++\xi^-)}d\xi^+d\xi^-.
\end{equation}
where the light-cone cordinates are
\begin{equation}
    \xi^+=\frac{1}{2}(R+\tau), \quad \xi^-=\frac{1}{2}(R-\tau).
\end{equation}  
They are related to the the null coordinates in Minkoski spacetime via
\begin{equation}\label{e:coordtransf}
    u=\pm\frac{1}{2\be}e^{-2\be\xi^-}, \quad v=\pm\frac{1}{2\be}e^{-2\be\xi^+}.
\end{equation}
The $\pm$ signs represent the right and left Rindler wedges, respectively. The horizon is located at $R\rightarrow\infty$ for either wedge.

With the potential $V=m_0^2(1-\cos\phi)$, the field equation in the Rindler space is 
\begin{equation}
    \pa_+\pa_-\phi-m_0^2e^{-2\be(\xi^++\xi^-)}\sin\phi=0.
\end{equation}
This SG equation belongs to one of the SG equations in inhomogeneous media \cite{Kundu:2007jh}, whose effective mass is spacetime-dependent.  

Its solutions in the Rindler space context are discussed in \cite{Li:2026ihw}. It looks like that the soliton in Minkowski spacetime ``splits'' into two correlated solitons in the two Rindler wedges. With the coordinate transformations (\ref{e:coordtransf}), the coorresponding kink solutions are found to be
\begin{equation}\label{e:rightkink}
    \phi^{(R)}_{\text{K}}=4\arctan e^{\ga-\ga_0},
\end{equation}
\begin{equation}\label{e:leftkink}
    \phi^{(L)}_{\text{K}}=4\arctan e^{-\ga-\ga_0},
\end{equation}
where
\begin{equation}
    \ga=\frac{m_0}{\be}e^{-\be R}\cosh(\be\tau-\th_0)=\frac{m_0}{2\be}(e^{-2\be\xi^++\th_0}+e^{-2\be\xi^--\th_0}).
\end{equation}
The constant $\ga_0$ is related to the center of the soliton in Minkowski spacetime: $\ga_0=m_0\cosh\th_0x_0$.
 
The components of the energy-momentum tensor are
\begin{equation}\label{e:energy}
    T_{\tau\tau}=\frac{1}{2}\left[(\pa_\tau\phi)^2+(\pa_R\phi)^2\right]+e^{-2\be R}V, 
\end{equation}
\begin{equation}\label{e:momentum}
    T_{\tau R}=T_{R\tau}=\pa_\tau\phi\pa_R\phi, 
\end{equation}
\begin{equation}\label{e:pressure}
    T_{RR}=\frac{1}{2}\left[(\pa_\tau\phi)^2+(\pa_R\phi)^2\right]-e^{-2\be R}V.
\end{equation}
Their distribution is found to be wave packet like, representing solitons propagating from the past horizon to the future horizon.

For later use, we define
\begin{equation}\label{e:X}
    X_\pm\equiv\pa_\pm^2\phi+2\be\pa_\pm\phi=e^{-2\be\xi^\pm}\pa_\pm\left(e^{2\be\xi^\pm}\pa_\pm\phi\right),
\end{equation}
\begin{equation}\label{e:Y}
    Y_\pm \equiv\pa_\pm^3\phi+6\be\pa_\pm^2\phi+8\be^2\pa_\pm\phi=e^{-4\be\xi^\pm}\pa_\pm\left[e^{2\be\xi^\pm}\pa_\pm\left(e^{2\be\xi^\pm}\pa_\pm\phi\right)\right].
\end{equation}
For the right kink solution (\ref{e:rightkink}), we have the following results
\begin{equation}\label{e:rkinkrel1}
    \cos\phi=\frac{\sinh^2(\ga-\ga_0)-1}{\cosh^2(\ga-\ga_0)}, \quad \sin\phi=-\frac{2\sinh(\ga-\ga_0)}{\cosh^2(\ga-\ga_0)},
\end{equation}
\begin{equation}\label{e:rkinkrel2}
    \pa_\pm\phi=-\frac{2m_0}{\cosh(\ga-\ga_0)}e^{-2\be\xi^\pm\pm\th_0},
\end{equation}
\begin{equation}\label{e:rkinkrel3}
    X_\pm=-\frac{1}{2}\sinh(\ga-\ga_0)(\pa_\pm\phi)^2,
\end{equation}
\begin{equation}\label{e:rkinkrel4}
    Y_\pm=\frac{1}{4}[\sinh^2(\ga-\ga_0)-1](\pa_\pm\phi)^3.
\end{equation}

\section{Conserved charges}
\label{sec:concharge}

\subsection{The Lax pair}

The SG equation can be re-expressed as the linear equations
\begin{equation}\label{e:lineq}
    (\pa_+-A_+)\Psi=0, \quad (\pa_--A_-)\Psi=0,
\end{equation}
if the Lax pair $A_\pm$ satisfies the flatness condition
\begin{equation}
    \pa_+A_--\pa_-A_+ + [A_-,\, A_+]=0.
\end{equation}

In terms of the Lax pair for the SG equation in Minkowski spacetime given in Appendix, we can write the Lax pair in Rindler wedges as
\begin{equation}\label{e:rLaxp}
    A_\pm^{(R)}=\mp\frac{i}{4}\partial_\pm\phi\,\si_3-\frac{i}{2}m_0\la^{\mp1}e^{-2\be\xi^\pm}\left(\sin\frac{\phi}{2}\,\si_2\mp\cos\frac{\phi}{2}\,\si_1\right),
\end{equation}
\begin{equation}\label{e:lLaxp}
    A_\pm^{(L)}=\mp\frac{i}{4}\partial_\pm\phi\,\si_3+\frac{i}{2}m_0\la^{\mp1}e^{-2\be\xi^\pm}\left(\sin\frac{\phi}{2}\,\si_2\mp\cos\frac{\phi}{2}\,\si_1\right),
\end{equation}
where $\la\in\mathbb{C}$ is the spectral parameter and $\si_i$ are the Pauli matrices.

\subsection{Conserved current}

Denote the components of the vector $\Psi$ in the linear equations (\ref{e:lineq}) as 
\begin{equation}
    \Psi=\left(\begin{matrix}
    \Psi_A \\ \Psi_B
    \end{matrix}\right).
\end{equation}
Then we can decompose the linear equations in the right wedge as
\begin{equation}\label{e:rightcurrent}
    \pa_+\Psi_i=J_{i+}^{(R)}\Psi_i, \quad \pa_-\Psi_i=-J_{i-}^{(R)}\Psi_i,
\end{equation}
where $i=A, B$. Decompose the ones in the left wedge as
\begin{equation}\label{e:leftcurrent}
    \pa_+\Psi_i=-J_{i+}^{(L)}\Psi_i, \quad \pa_-\Psi_i=J_{i-}^{(L)}\Psi_i.
\end{equation}
It can be checked that the currents obey the conservation laws
\begin{equation}
    \nabla_-J_i^{(R,L)+}+\nabla_+J_i^{(R,L)-}=\nabla_\mu J_i^{(R,L)\mu}=0,
\end{equation}
with
\begin{equation}
    J_{iR}^{(R,L)}=\frac{1}{2}\left(J_{i-}^{(R,L)}+J_{i+}^{(R,L)}\right), \quad J_{i\tau}^{(R,L)}=\frac{1}{2}\left(J_{i-}^{(R,L)}-J_{i+}^{(R,L)}\right).
\end{equation}
The currents admit the freedom of gauge transformations:
\begin{equation}
    J_{i+}^{(R,L)}\rightarrow J_{i+}^{(R,L)}+\frac{i}{4}\pa_+\La_i^{(R,L)},
\end{equation}
\begin{equation}
    J_{i-}^{(R,L)}\rightarrow J_{i-}^{(R,L)}-\frac{i}{4}\pa_-\La_i^{(R,L)},
\end{equation}
for arbitrary functions $\La_i^{(R,L)}$. We only consider the case that $\La_A^{(R,L)}=\La_B^{(R,L)}$ and denote them as $\La^{(R,L)}$.

\subsection{Charge and flux}

From the currents, we can define the charges on a constant time slice
\begin{equation}
    Q_i^{(R,L)}=\int d\Si^\tau J_{i\tau}^{(R,L)}=\frac{1}{2}\int_{-\infty}^{\infty}(J_{i+}^{(R,L)}-J_{i-}^{(R,L)})dR,
\end{equation}
and the total flux of charge through a point at all time
\begin{equation}
    F_i^{(R,L)}=\int d\Si^R J_{iR}^{(R,L)}=-\frac{1}{2}\int_{-\infty}^{\infty}(J_{i+}^{(R,L)}+J_{i-}^{(R,L)})d\tau.
\end{equation}
where $d\Si^\mu$ are the directed area elements.

The charge is conserved if it satisfies the boundary condition
\begin{equation}\label{e:bd}
    \frac{dQ_i^{(R,L)}}{d\tau}=-J_{iR}^{(R,L)}\Big|_{R\rightarrow-\infty}^{R\rightarrow\infty}=0.
\end{equation}
In what follows, we construct such conserved charges by fixing the boundary conditions in each Rindler wedge.

\section{The right wedge}
\label{sec:Rwedge}

Allowing the gauge freedom, we can write down the components of the currents from the Lax pair (\ref{e:rLaxp}) on the right wedge
\begin{equation}
    J_{A\pm}^{(R)}=-\frac{i}{4}\pa_\pm\phi+\frac{i}{2}m_0\la^\mp e^{-2\be\xi^\pm\pm\frac{i}{2}\phi}\Ga_A\pm\frac{i}{4}\pa_\pm\La^{(R)},
\end{equation}
\begin{equation}
    J_{B\pm}^{(R)}=\frac{i}{4}\pa_\pm\phi+\frac{i}{2}m_0\la^\mp e^{-2\be\xi^\pm\mp\frac{i}{2}\phi}\Ga_B\pm\frac{i}{4}\pa_\pm\La^{(R)},
\end{equation}
where the auxiliary functions $\Ga_A=1/\Ga_B=\Psi_B/\Psi_A$. 

The charges are the integral of the temporal currents on a fixed time slice
\begin{equation}
    Q_A^{(R)}=\frac{i}{4}\int_{-\infty}^{\infty}\left[-\pa_\tau\phi+m_0\Ga_A\left(\la^{-1}e^{-2\be\xi^++\frac{i}{2}\phi}-\la e^{-2\be\xi^--\frac{i}{2}\phi}\right)+\pa_R\La^{(R)}\right]dR,
\end{equation}
\begin{equation}
    Q_B^{(R)}=\frac{i}{4}\int_{-\infty}^{\infty}\left[\pa_\tau\phi+m_0\Ga_B\left(\la^{-1}e^{-2\be\xi^+-\frac{i}{2}\phi}-\la e^{-2\be\xi^-+\frac{i}{2}\phi}\right)+\pa_R\La^{(R)}\right]dR.
\end{equation}
The spatial currents are 
\begin{equation}
    J_{AR}^{(R)}=\frac{i}{4}\left[-\pa_R\phi+m_0\Ga_A\left(\la^{-1}e^{-2\be\xi^++\frac{i}{2}\phi}+\la e^{-2\be\xi^--\frac{i}{2}\phi}\right)+\pa_\tau\La^{(R)}\right],
\end{equation}
\begin{equation}
    J_{BR}^{(R)}=\frac{i}{4}\left[\pa_R\phi+m_0\Ga_B\left(\la^{-1}e^{-2\be\xi^+-\frac{i}{2}\phi}+\la e^{-2\be\xi^-+\frac{i}{2}\phi}\right)+\pa_\tau\La^{(R)}\right].
\end{equation}

If $\Ga_i$ and $\La^{(R)}$ are fixed, we can obtain the conserved charges and fluxes. The auxiliary functions $\Ga_i$ satisfy the following Riccati equations
\begin{equation}
    \pa_-\Ga_A=-\frac{i}{2}\pa_-\phi\Ga_A+\frac{i}{2}\la m_0e^{-2\be\xi^-}\left(\Ga_A^2e^{-\frac{i}{2}\phi}-e^{\frac{i}{2}\phi}\right),
\end{equation}
\begin{equation}
    \pa_+\Ga_A=\frac{i}{2}\pa_+\phi\Ga_A+\frac{i}{2\la}m_0e^{-2\be\xi^+}\left(e^{-\frac{i}{2}\phi}-\Ga_A^2e^{\frac{i}{2}\phi}\right),
\end{equation}
and
\begin{equation}
    \pa_-\Ga_B=\frac{i}{2}\pa_-\phi\Ga_B+\frac{i}{2}\la m_0e^{-2\be\xi^-}\left(\Ga_B^2e^{\frac{i}{2}\phi}-e^{-\frac{i}{2}\phi}\right),
\end{equation}
\begin{equation}
    \pa_+\Ga_B=-\frac{i}{2}\pa_+\phi\Ga_B+\frac{i}{2\la}m_0e^{-2\be\xi^+}\left(e^{\frac{i}{2}\phi}-\Ga_B^2e^{-\frac{i}{2}\phi}\right).
\end{equation}
So they are related
\begin{equation}
    \Ga_B(\phi)=\Ga_A(-\phi).
\end{equation}
The Riccati equations are irrelevant to $\La^{(R)}$ and so can be solved independentely. These non-linear equations are usually solved by expanding the auxiliar fields on specific poles, i.e., $\la\rightarrow\infty$ and $\la=0$. Thus, an infinite series of conserved charges and fluxes can be constructed order by order by adjusting the boundary conditions with $\La^{(R)}$.

\subsection{Expansion on $\la\rightarrow\infty$}

In this case, $\Ga_i$ are expanded as 
\begin{equation}
    \Ga_i=\sum_{n=0}^\infty\Ga_{i,-n}\la^{-n}.
\end{equation}
The coefficients of the first few orders of $\Ga_A$ can be found from the Riccati equations
\begin{equation}
    \Ga_{A,-0}=e^{\frac{i}{2}\phi},
\end{equation}
\begin{equation}
    \Ga_{A,-1}=\frac{1}{m_0}e^{2\be\xi^-+\frac{i}{2}\phi}\pa_-\phi,
\end{equation}
\begin{equation}
    \Ga_{A,-2}=-\frac{i}{m_0^2}e^{2\be\xi^-}\pa_-\left(e^{2\be\xi^-+\frac{i}{2}\phi}\pa_-\phi\right),
\end{equation}
\begin{equation}
    \Ga_{A,-3}=-\frac{1}{m_0^3}e^{6\be\xi^-+\frac{i}{2}\phi}\left(Y_-+iX_-\pa_-\phi\right).  
\end{equation}
Since $\Ga_B(\phi)=\Ga_A(-\phi)$, their coefficients at each oder is also related
\begin{equation}
    \Ga_{B,-n}(\phi)=\Ga_{A,-n}(-\phi).
\end{equation}

Accodinglly, other quantities are expanded as
\begin{equation}
    \La^{(R)}=\La_{d}^{(R)}\la+\sum_{n=0}^\infty\La_{-n}^{(R)}\la^{-n},
\end{equation}
\begin{equation}
    J_{iR}^{(R)}=J_{iR,d}^{(R)}\la+\sum_{n=0}^\infty J_{iR,-n}^{(R)}\la^{-n},
\end{equation}
\begin{equation}
    Q_i^{(R)}=Q_{i,d}^{(R)}\la+\sum_{n=0}^\infty Q_{i,-n}^{(R)}\la^{-n}.
\end{equation}
The indice $d$ denotes the divergent term. The flux $F_i^{(R)}$, as an integral of $J_{iR}^{(R)}$, is also expanded.

\subsubsection{The divergent term}
    
The divergent term of $J_{i}^{(R)}$ is the coefficients of the order of $\la$
\begin{equation}
    J_{iR,d}^{(R)}=\frac{i}{4}\left(m_0e^{-2\be\xi^-}+\pa_\tau\La_d^{(R)}\right).
\end{equation}
The boundary condition (\ref{e:bd}) is satisfied if 
\begin{equation}
    \La_{d}^{(R)}=\frac{m_0}{\be}e^{2\be\xi^+} \text{ or } -\frac{m_0}{\be}e^{-2\be\xi^-}.
\end{equation}
For either case, the divergent term is canceled out
\begin{equation}
    Q_{i,d}^{(R)}=\frac{i}{4}\int_{-\infty}^{\infty}\left(-m_0e^{-2\be\xi^-}+\pa_R\La_d^{(R)}\right)dR=0.
\end{equation}
But the first option should be abandoned because it leads to divergent $F_{i,d}$.

\subsubsection{$Q_{i,-0}^{(R)}$}

The zero-th order spatial currents are
\begin{equation}
    J_{AR,-0}^{(R)}=\frac{i}{4}\pa_\tau\left(\La_{-0}^{(R)}-\phi\right), \quad J_{BR,-0}^{(R)}=\frac{i}{4}\pa_\tau\left(\La_{-0}^{(R)}+\phi\right).
\end{equation}
In terms of the result (\ref{e:rkinkrel2}), $\pa_\tau\phi$ vanishes as $R\rightarrow\pm\infty$. So we get the conserved charges for appropriate $\La_{-0}^{(R)}$, e.g., it is a function of $\phi$: $\La_{-0}^{(R)}=f(\phi)$
\begin{equation}
    Q_{A,-0}^{(R)}=\frac{i}{4}\int_{-\infty}^{\infty}\pa_R\left(\La_{-0}^{(R)}-\phi\right)dR,
\end{equation}
\begin{equation}
    Q_{B,-0}^{(R)}=\frac{i}{4}\int_{-\infty}^{\infty}\pa_R\left(\La_{-0}^{(R)}+\phi\right)dR.
\end{equation}

\subsubsection{$Q_{i,-1}^{(R)}$}

The first-order coefficients of the expanded $J_{iR}^{(R)}$ are
\begin{equation}
    J_{AR,-1}^{(R)}=\frac{1}{4m_0}\left[im_0\left(m_0e^{-2\be\xi^++i\phi}+\pa_\tau\La^{(R)}_{-1}\right)+e^{2\be\xi^-}\left(X_-+\frac{i}{2}(\pa_-\phi)^2\right)\right],
\end{equation}
\begin{equation}
    J_{BR,-1}^{(R)}=\frac{1}{4m_0}\left[im_0\left(m_0e^{-2\be\xi^+-i\phi}+\pa_\tau\La^{(R)}_{-1}\right)-e^{2\be\xi^-}\left(X_--\frac{i}{2}(\pa_-\phi)^2\right)\right].
\end{equation}
In terms of the relations (\ref{e:rkinkrel2}) and (\ref{e:rkinkrel3}), the part in the second big brace tends to zero as $R\rightarrow\pm\infty$. So the boundary conditon for conservation  is
\begin{equation}
    \left(m_0e^{-2\be\xi^+\pm i\phi}+\pa_\tau\La^{(R)}_{-1}\right)|_{R\rightarrow-\infty}=\left(\pa_\tau\La^{(R)}_{-1}\right)|_{R\rightarrow\infty}.
\end{equation}
There are many options for $\La_{-1}^{(R)}$. For example, it can take the following forms
\begin{equation}
    \La_{-1}^{(R)}=\frac{m_0}{\be}e^{-2\be\xi^+} \quad\text{ or }\quad \frac{m_0}{\be}e^{-2\be\xi^+\pm i\phi}.
\end{equation}
Here, we choose the first gauge. The charges are
\begin{equation}
    Q_{A,-1}^{(R)}=-\frac{1}{4m_0}\int_{-\infty}^{\infty}\left[e^{2\be\xi^-}\left(X_-+\frac{i}{2}(\pa_-\phi)^2\right)-im_0^2e^{-2\be\xi^+}(e^{i\phi}-1)\right]dR,
\end{equation}
\begin{equation}
    Q_{B,-1}^{(R)}=\frac{1}{4m_0}\int_{-\infty}^{\infty}\left[e^{2\be\xi^-}\left(X_--\frac{i}{2}(\pa_-\phi)^2\right)+im_0^2e^{-2\be\xi^+}\left(e^{-i\phi}-1\right)\right]dR.
\end{equation}
The latter solutions also provide conserved charges.

\subsubsection{$Q_{i,-2}^{(R)}$}

At the second order, we have
\begin{equation}
    J_{AR,-2}^{(R)}=\frac{i}{4}\left\{\pa_\tau\La^{(R)}_{-2}+e^{-2\be\tau+i\phi}\pa_-\phi-\frac{1}{m_0^2}e^{4\be\xi^-}\left[Y_-+iX_-(\pa_-\phi)\right]\right\},
\end{equation}
\begin{equation}
    J_{BR,-2}^{(R)}=\frac{i}{4}\left\{\pa_\tau\La^{(R)}_{-2}-e^{-2\be\tau-i\phi}\pa_-\phi+\frac{1}{m_0^2}e^{4\be\xi^-}\left[Y_--iX_-(\pa_-\phi)\right]\right\}.
\end{equation}
The terms in the square bracket tend to zero as $R\rightarrow\pm\infty$ in terms of asymptotical behaviour of $X_-$ and $Y_-$. So a simple choice of the gauge parameter is 
\begin{equation}
    \La^{(R)}_{-2}=0.
\end{equation}
In this case, the charges are
\begin{equation}
    Q_{A,-2}^{(R)}=\frac{i}{4}\int_{-\infty}^{\infty}\left\{e^{-2\be\tau+i\phi}\pa_-\phi+\frac{1}{m_0^2}e^{4\be\xi^-}\left[Y_-+iX_-(\pa_-\phi)\right]\right\}dR,
\end{equation}
\begin{equation}
    Q_{B,-2}^{(R)}=-\frac{i}{4}\int_{-\infty}^{\infty}\left\{e^{-2\be\tau-i\phi}\pa_-\phi+\frac{1}{m_0^2}e^{4\be\xi^-}\left[Y_--iX_-(\pa_-\phi)\right]\right\}dR.
\end{equation}

\subsection{Expansion on $\la=0$}

The expansion form is
\begin{equation}
    \Ga_i=\sum_{n=0}^\infty\Ga_{i,+n}\la^{n}.
\end{equation}
The solutions of leading orders to the Riccati equations are
\begin{equation}
    \Ga_{A,+0}=e^{-\frac{i}{2}\phi},
\end{equation}
\begin{equation}
    \Ga_{A,+1}=\frac{1}{m_0}e^{2\be\xi^+-\frac{i}{2}\phi}\pa_+\phi,
\end{equation}
\begin{equation}
    \Ga_{A,+2}=\frac{i}{m_0^2}e^{2\be\xi^+}\pa_+\left(e^{2\be\xi^+-\frac{i}{2}\phi}\pa_+\phi\right),
\end{equation}
\begin{equation}
    \Ga_{A,+3}=-\frac{1}{m_0^3}e^{6\be\xi^+-\frac{i}{2}\phi}\left(Y_+-iX_+\pa_+\phi\right). 
\end{equation}

The other relevant quantities are expanded as
\begin{equation}
    \La^{(R)}=\sum_{n=0}^\infty\La_{+n}^{(R)}\la^{n},
\end{equation}
\begin{equation}
    J_{iR}^{(R)}=\sum_{n=0}^\infty J_{iR,+n}^{(R)}\la^{n},
\end{equation}
\begin{equation}
    Q_i^{(R)}=\sum_{n=0}^\infty Q_{i,+n}^{(R)}\la^{n}.
\end{equation}
Here, we omit the divergent term since it is required to vanish. 

\subsubsection{$Q_{i,+0}^{(R)}$}

The zero-th order spatial currents are
\begin{equation}
    J_{AR,+0}^{(R)}=\frac{i}{4}\pa_\tau\left(\La_{+0}^{(R)}+\phi\right), \quad J_{BR,+0}^{(R)}=\frac{i}{4}\pa_\tau\left(\La_{+0}^{(R)}-\phi\right).
\end{equation}
A choice of $\La_{+0}^{(R)}$ is: $\La_{+0}^{(R)}=g(\phi)$. The conserved charges are
\begin{equation}
    Q_{A,+0}^{(R)}=\frac{i}{4}\int_{-\infty}^{\infty}\pa_R\left(\La_{+0}^{(R)}+\phi\right)dR, \quad Q_{B,+0}^{(R)}=\frac{i}{4}\int_{-\infty}^{\infty}\pa_R\left(\La_{+0}^{(R)}-\phi\right)dR.
\end{equation}

\subsubsection{$Q_{i,+1}^{(R)}$}

The first-order coefficients of the spatial currents are
\begin{equation}
    J_{AR,+1}^{(R)}=\frac{1}{4m_0}\left[-e^{2\be\xi^+}\left(X_+-\frac{i}{2}(\pa_+\phi)^2\right)+im_0\left(m_0e^{-2\be\xi^--i\phi}+\pa_\tau\La^{(R)}_{+1}\right)\right],
\end{equation}
\begin{equation}
    J_{BR,+1}^{(R)}=\frac{1}{4m_0}\left[e^{2\be\xi^+}\left(X_++\frac{i}{2}(\pa_+\phi)^2\right)+im_0\left(m_0e^{-2\be\xi^-+i\phi}+\pa_\tau\La^{(R)}_{+1}\right)\right].
\end{equation}
The boundary condition is
\begin{equation}
    \left(m_0e^{-2\be\xi^-\pm i\phi}+\pa_\tau\La^{(R)}_{+1}\right)|_{R\rightarrow-\infty}=\left(\pa_\tau\La^{(R)}_{+1}\right)|_{R\rightarrow\infty}.
\end{equation}
The solution of $\La_{+1}^{(R)}$ can be
\begin{equation}
    \La_{+1}^{(R)}=-\frac{m_0}{\be}e^{-2\be\xi^-} \quad\text{ or }\quad -\frac{m_0}{\be}e^{-2\be\xi^-\pm i\phi}.
\end{equation}
We still choose the first gauge. The conserved charges at this order are
\begin{equation}
    Q_{A,-1}^{(R)}=-\frac{1}{4m_0}\int_{-\infty}^{\infty}\left[e^{2\be\xi^+}\left(X_++\frac{i}{2}(\pa_+\phi)^2\right)+im_0^2e^{-2\be\xi^-}(e^{-i\phi}-1)\right]dR,
\end{equation}
\begin{equation}
    Q_{B,-1}^{(R)}=\frac{1}{4m_0}\int_{-\infty}^{\infty}\left[e^{2\be\xi^+}\left(X_+-\frac{i}{2}(\pa_+\phi)^2\right)-im_0^2e^{-2\be\xi^-}\left(e^{i\phi}-1\right)\right]dR.
\end{equation}

\subsubsection{$Q_{i,+2}^{(R)}$}

The second-order coefficients are
\begin{equation}
    J_{AR,+2}^{(R)}=\frac{i}{4}\left\{\pa_\tau\La^{(R)}_{+2}+e^{2\be\tau-i\phi}\pa_+\phi-\frac{1}{m_0^2}e^{4\be\xi^+}\left[Y_+-iX_+(\pa_+\phi)\right]\right\},
\end{equation}
\begin{equation}
    J_{BR,+2}^{(R)}=\frac{i}{4}\left\{\pa_\tau\La^{(R)}_{+2}-e^{2\be\tau+i\phi}\pa_+\phi+\frac{1}{m_0^2}e^{4\be\xi^+}\left[Y_++iX_+(\pa_+\phi)\right]\right\},
\end{equation}
A simple form of the gauge parameter is 
\begin{equation}
    \La^{(R)}_{+2}=0.
\end{equation}
Then we have
\begin{equation}
    Q_{A,+2}^{(R)}=-\frac{i}{4}\int_{-\infty}^{\infty}\left\{e^{2\be\tau-i\phi}\pa_+\phi+\frac{1}{m_0^2}e^{4\be\xi^+}\left[Y_+-iX_+(\pa_+\phi)\right]\right\}dR,
\end{equation}
\begin{equation}
    Q_{B,+2}^{(R)}=\frac{i}{4}\int_{-\infty}^{\infty}\left\{e^{2\be\tau+i\phi}\pa_+\phi+\frac{1}{m_0^2}e^{4\be\xi^+}\left[Y_++iX_+(\pa_+\phi)\right]\right\}dR.
\end{equation}

\section{Combinations}
\label{sec:combination}

We combine the charges and fluxes by defining
\begin{equation}
    \widetilde{\mathcal{Q}}_{\pm n}^{(R)}\equiv Q_{B,\pm n}^{(R)}-Q_{A,\pm n}^{(R)},
\end{equation}
\begin{equation}
    \widetilde{\mathcal{F}}_{\pm n}^{(R)}\equiv F_{B,\pm n}^{(R)}-F_{A,\pm n}^{(R)},
\end{equation}
and
\begin{equation}
    \mathcal{Q}_{\pm n}^{(R)}\equiv Q_{B,\pm n}^{(R)}+Q_{A,\pm n}^{(R)},
\end{equation}
\begin{equation}
    \mathcal{F}_{\pm n}^{(R)}\equiv F_{B,\pm n}^{(R)}+F_{A,\pm n}^{(R)}.
\end{equation}
In the formmer combinations, the gauge parameters $\La_{\pm n}^{R}$ cancel out. So they are gauge invariant. But the latter combinations depend on the gauge parameters.

\subsection{The zero-th order}

For the general $\La_{-0}^{(R)}$ and $\La_{+0}^{(R)}$, we have
\begin{equation}
    \widetilde{\mathcal{Q}}_{\pm0}^{(R)}=\mp\frac{i}{2}\int_{-\infty}^{\infty}\pa_R\phi dR,
\end{equation}
and
\begin{equation}
    \mathcal{Q}_{\pm0}^{(R)}=\frac{i}{2}\int_{-\infty}^{\infty}\pa_R\La_{\pm0}^{(R)}dR.
\end{equation}
The former are propotional to the topological charges.

The fluxes at this order are all zero by inserting the soliton solution:
\begin{equation}
    \widetilde{\mathcal{F}}_{\pm 0}^{(R)}=\mp\frac{i}{2}\int_{-\infty}^{\infty}\pa_\tau\phi d\tau=0,
\end{equation}
\begin{equation}
    \mathcal{F}_{\pm 0}^{(R)}=\frac{i}{2}\int_{-\infty}^{\infty}\pa_\tau\La_{\pm 0}^{(R)} d\tau=0,
\end{equation}
if $\La_{\pm 0}^{(R)}$ are functions of $\phi$. This implies that the soliton turns back to the horizon after emission from the horizon, as dicussed in our previous work \cite{Li:2026ihw}.

\subsection{The first order}

(1) The first-oder gauge invariant charges are expressed as
\begin{align}
    \widetilde{\mathcal{Q}}_{\pm1}^{(R)} &=\frac{1}{2m_0}\int_{-\infty}^{\infty}\left(e^{2\be\xi^\pm}X_\pm+m_0^2\sin\phi e^{-2\be\xi^\mp}\right)dR \nonumber \\
    &=\frac{1}{m_0}\int_{-\infty}^{\infty}\pa_R\left(e^{2\be\xi^\pm}\pa_\pm\phi\right)dR. 
\end{align}
The SG equaiton is applied in deriving the second line from the first one.

Inserting the kink solution, we can calculate the charges
\begin{equation}
    \widetilde{\mathcal{Q}}_{\pm1}^{(R)}=-\frac{2e^{\pm\th_0}}{\cosh\ga_0}.
\end{equation}
They are constant, but non-vanishing. However, the total fluxes of charges through a point are zero
\begin{equation}
    \widetilde{\mathcal{F}}_{\pm1}^{(R)}=\frac{1}{m_0}\int_{-\infty}^{\infty}\pa_\tau\left(e^{2\be\xi^\pm}\pa_\pm\phi\right)d\tau=0,
\end{equation}
implying a forth and back motion.

(2) The gauge dependent charges are
\begin{align}
    \mathcal{Q}_{\pm1}^{(R)}
    &= \frac{i}{2m_0}\int_{-\infty}^{\infty}\left[\pm\frac{1}{2}(\pa_\pm\phi)^2e^{2\be\xi^\pm}+m_0\left(\pa_R\La_{\pm1}^{(R)}\mp m_0e^{-2\be\xi^\mp}\cos\phi\right)\right]dR \nonumber \\
    &= \pm\frac{i}{2m_0}\int_{-\infty}^{\infty}e^{2\be\xi^\pm}\left[\frac{1}{2}(\pa_\pm\phi)^2+m_0^2e^{-2\be R}\left(1-\cos\phi\right)\right]dR.
\end{align}

By inserting the kink solution, they are
\begin{equation}
    \mathcal{Q}_{\pm 1}^{(R)}=\pm2ie^{\pm\th_0}(1+\tanh\ga_0),
\end{equation}
\begin{equation}
    E^{(R)}=-im_0\left(\mathcal{Q}_{-1}^{(R)}-\mathcal{Q}_{+1}^{(R)}\right)=-4m_0\cosh\th_0(1+\tanh\ga_0),
\end{equation} 
\begin{equation}
    P^{(R)}=-im_0\left(\mathcal{Q}_{-1}^{(R)}+\mathcal{Q}_{+1}^{(R)}\right)=4m_0\sinh\th_0(1+\tanh\ga_0).
\end{equation}
Obviously, they are not the energy and momentum of the soliton, which is given in Eqs.\ (\ref{e:energy}) and (\ref{e:momentum}). This is not like the Minkowski case, which is shown in Appendix.

Similarly, the corresponding fluxes vanish
\begin{equation}
    \mathcal{F}_{\pm1}^{(R)}=\frac{i}{2m_0}\int_{-\infty}^{\infty}e^{2\be\xi^\pm}\left[\frac{1}{2}(\pa_\pm\phi)^2-m_0^2e^{-2\be R}\left(1-\cos\phi\right)\right]d\tau=0.
\end{equation}

\subsection{The second order}

(1) The second-order gauge independent charges are
\begin{align}
    \widetilde{\mathcal{Q}}_{\pm2}^{(R)} &= \pm\frac{i}{2}\int_{-\infty}^{\infty}\left(e^{\pm2\be\tau}\cos\phi\pa_\pm\phi+\frac{1}{m_0^2}e^{4\be\xi^\pm}Y_\pm\right)dR \nonumber \\
    &= \pm\frac{i}{m_0^2}\int_{-\infty}^{\infty}\pa_R\left[e^{2\be\xi^\pm}\pa_\pm\left(e^{2\be\xi^\pm}\pa_\pm\phi\right)\right]dR.
\end{align}
In deriving the final results, we have used the SG equaiton. Inserting the right-wedge kink solution, we have 
\begin{equation}
    \widetilde{\mathcal{Q}}_{\pm2}^{(R)}=\pm2ie^{\pm\th_0}\frac{\sinh\ga_0}{\cosh^2\ga_0}.
\end{equation}
Again, they are constant but non-vanishing generally, except for the centered case $\ga_0=0$.

\begin{equation}
    \widetilde{\mathcal{F}}_{\pm2}^{(R)}=\pm\frac{i}{m_0^2}\int_{-\infty}^{\infty}\pa_\tau\left[e^{2\be\xi^\pm}\pa_\pm\left(e^{2\be\xi^\pm}\pa_\pm\phi\right)\right]d\tau=0.
\end{equation}

(2) For the gauge choice $\La^{(R)}_{-2}=\La^{(R)}_{+2}=0$, the gauge dependent charges are
\begin{align}
    \mathcal{Q}_{\pm2}^{(R)} &= -\frac{1}{2m_0^2}\int_{-\infty}^{\infty}e^{4\be\xi^\pm}\pa_\pm\phi\left(X_\pm+m_0^2 e^{-2\be R}\sin\phi\right)dR \nonumber \\
    &= -\frac{1}{2m_0^2}\int_{-\infty}^{\infty}\pa_R\left[e^{4\be\xi^\pm}(\pa_\pm\phi)^2\right]dR.
\end{align}
With the kink solution, we can find that they are proportional to the above gauge indepdent charges. The fluxes $\mathcal{F}_{-2}^{(R)}$ and $\mathcal{F}_{+2}^{(R)}$ vanish as well.

\section{Relation to the left wedge}
\label{sec:Lwedge}

We can calculate the charges and fluxes in the left Rindler wedge in the same way. The components of the currents on the left wedges are given by
\begin{equation}
    J_{A\pm}^{(L)}=\frac{i}{4}\pa_\pm\phi+\frac{i}{2}m_0\la^\mp e^{-2\be\xi^\pm\pm\frac{i}{2}\phi}\Ga_A\pm\frac{i}{4}\pa_\pm\La^{(L)},
\end{equation}
\begin{equation}
    J_{B\pm}^{(L)}=-\frac{i}{4}\pa_\pm\phi+\frac{i}{2}m_0\la^\mp e^{-2\be\xi^\pm\mp\frac{i}{2}\phi}\Ga_B\pm\frac{i}{4}\pa_\pm\La^{(L)},
\end{equation}
So we have
\begin{equation}
    Q_A^{(L)}=\frac{i}{4}\int_{-\infty}^{\infty}\left[\pa_\tau\phi+m_0\Ga_A\left(\la^{-1}e^{-2\be\xi^++\frac{i}{2}\phi}-\la e^{-2\be\xi^--\frac{i}{2}\phi}\right)+\pa_R\La^{(L)}\right]dR,
\end{equation}
\begin{equation}
    Q_B^{(L)}=\frac{i}{4}\int_{-\infty}^{\infty}\left[-\pa_\tau\phi+m_0\Ga_B\left(\la^{-1}e^{-2\be\xi^+-\frac{i}{2}\phi}-\la e^{-2\be\xi^-+\frac{i}{2}\phi}\right)+\pa_R\La^{(L)}\right]dR,
\end{equation}
and
\begin{equation}
    J_{AR}^{(L)}=\frac{i}{4}\left[\pa_R\phi+m_0\Ga_A\left(\la^{-1}e^{-2\be\xi^++\frac{i}{2}\phi}+\la e^{-2\be\xi^--\frac{i}{2}\phi}\right)+\pa_\tau\La^{(L)}\right],
\end{equation}
\begin{equation}
    J_{BR}^{(L)}=\frac{i}{4}\left[-\pa_R\phi+m_0\Ga_B\left(\la^{-1}e^{-2\be\xi^+-\frac{i}{2}\phi}+\la e^{-2\be\xi^-+\frac{i}{2}\phi}\right)+\pa_\tau\La^{(L)}\right].
\end{equation}

Following the same steps, we can get the conserved charges and fluxes on the left wedge. The results can also be obtained directly in terms of the results on the right wedge and in the full Minkowski spacetime. But we need be aware of the difference of the null coordinate transformations (\ref{e:coordtransf}) to the two Rindler wedges and of the definitions of the currents (\ref{e:rightcurrent}), (\ref{e:leftcurrent}) on the two wedges. 

The charges and fluxes are found to be related to those on the right wedge. At even orders like $n=0,\,2$, we choose $\La^{(L)}_{\pm n}=-\La^{(R)}_{\pm n}$. The expressions of the charges $Q_{i,\pm0}^{(L)}$ and $Q_{i,\pm2}^{(L)}$ are respectively different from the ones of $Q_{i,\pm0}^{(R)}$ and $Q_{i,\pm2}^{(R)}$ by a negative sign. At odd order $n=1$, we choose $\La^{(L)}_{\pm n}=\La^{(R)}_{\pm n}$. The expressions of $Q_{i,\pm1}^{(L)}$ take the same form as $Q_{i,\pm1}^{(R)}$. But this does not mean the charges are necessarilly the same or opposite to the ones on the right wedge after inserting the kink solution $\phi_{\text{K}}^{(L)}$.

Based on them, we can construct the gauge independent and depent charges: $\widetilde{\mathcal{Q}}_{\pm n}^{(L)}$ and $\mathcal{Q}_{\pm n}^{(L)}$. By inserting the solution $\phi_{\text{K}}^{(L)}$, we have
\begin{equation}
    \widetilde{\mathcal{Q}}_{\pm1}^{(L)}=-\frac{2e^{\pm\th_0}}{\cosh\ga_0}=\widetilde{\mathcal{Q}}_{\pm1}^{(R)},
\end{equation}
\begin{equation}
    \mathcal{Q}_{\pm 1}^{(L)}=\mp2ie^{\pm\th_0}(1-\tanh\ga_0),
\end{equation}
\begin{equation}
    \widetilde{\mathcal{Q}}_{\pm2}^{(L)}=\mp2ie^{\pm\th_0}\frac{\sinh\ga_0}{\cosh^2\ga_0}=-\widetilde{\mathcal{Q}}_{\pm2}^{(R)},
\end{equation}
\begin{equation}
    \mathcal{Q}_{\pm 2}^{(L)}=-\mathcal{Q}_{\pm 2}^{(R)}.
\end{equation}

Thus, the charges in Rindler wedges and Minkowksi spacetime are correlated, i.e.,
\begin{equation}
    \widetilde{\mathcal{Q}}_{\pm 1}^{(L)}-\widetilde{\mathcal{Q}}_{\pm 1}^{(R)}=\widetilde{\mathcal{Q}}_{\pm 1}^{(M)}=0, \quad \mathcal{Q}_{\pm 1}^{(L)}-\mathcal{Q}_{\pm 1}^{(R)}=\mathcal{Q}_{\pm 1}^{(M)}=\mp4ie^{\pm\th_0},
\end{equation}
\begin{equation}
    \widetilde{\mathcal{Q}}_{\pm 2}^{(L)}+\widetilde{\mathcal{Q}}_{\pm 2}^{(R)}=\widetilde{\mathcal{Q}}_{\pm 2}^{(M)}=0, \quad \mathcal{Q}_{\pm 2}^{(L)}+\mathcal{Q}_{\pm 2}^{(R)}=\mathcal{Q}_{\pm 2}^{(M)}=0.
\end{equation}
The energy and momentum in Minkowski spacetime separate as
\begin{equation}
    E^{(L)}-E^{(R)}=E^{(M)},\quad P^{(L)}-P^{(R)}=P^{(M)},
\end{equation}
But, for all cases, the fluxes vanish
\begin{equation}
    \widetilde{\mathcal{F}}_{\pm n}^{(L)}=0, \quad \mathcal{F}_{\pm n}^{(L)}=0.
\end{equation}
The charges do not cross the horizon.

\section{Conclusion}
\label{sec:conclusion}

We construct conserved charges and fluxes for variable mass solitons in Rindler space by fixing the boundary conditions. Based on the anlysis on the gauge dependent and independent charges, we show that the charges on the two Rindler wedges combine to give rise to the charges in Minkowski spacetime, i.e., the Rindler solitons hold partial charges of the Minkowski soliton. Even when the Minkowski soliton is chargeless at one order, the solitons in Rindler wedges can hold non-vanishing charges at this order. We also verify that the total fluxes of charges through any point in Rindler space are zero in all cases. By contrast, the fluxes in Minkowski space are always equal to the corresponding charges. This is consistent with the picture that solitons in Rindler space are incoming from the horizon and return to the horizon eventually. So the Rindler solitons do not gain charges from or lose charges to the horizon. The charges are always retained in the Rindler wedge even though the soliton is propagating through the full Minkowski spacetime. In Rindler space, the conserved energy does not belong to the infinite set of conserved charges. It can flow through the horizon, as discussed in \cite{Li:2026ihw}.

\appendix

\section*{Appendix}

\setcounter{equation}{0}

\section{Charges and fluxes in Minkowski spacetime}

The kink solution in Minkowski spacetime take the same form $\phi^{(M)}_{\text{K}}=4\arctan e^{\ga-\ga_0}$, but with
\begin{equation}
    \ga=x\cosh\th_0-t\sinh\th_0=ve^{\th_0}+ue^{-\th_0},
\end{equation}
where the coordinates are 
\begin{equation}
    u=\frac{1}{2}(x+t), \quad v=\frac{1}{2}(x-t).
\end{equation}

The conserved charges in Minkowski spacetime have been well studied in various methods, e.g., \cite{Scott:1973eg,Yoon:1975ma,Habibullin:2007ww,Aguirre:2026jbx}. Here, we present the results by using the method adopted in the text. In the empty Minkowski spacetime, the Lax pair can be
\begin{equation}
    A_u=\frac{i}{4}\phi_u\,\si_3+\frac{i}{2}m_0\la\left(\sin\frac{\phi}{2}\,\si_2+\cos\frac{\phi}{2}\,\si_1\right),
\end{equation}
\begin{equation}
    A_v=-\frac{i}{4}\phi_v\,\si_3+\frac{i}{2}m_0\la^{-1}\left(\sin\frac{\phi}{2}\,\si_2-\cos\frac{\phi}{2}\,\si_1\right).
\end{equation}
In terms of the pair, the linear equations can decomposed as
\begin{equation}
    \pa_u\Psi_i=J_{iu}^{(M)}\Psi_i, \quad \pa_v\Psi_i=-J_{iv}^{(M)}\Psi_i.
\end{equation}
Then we can write the conserved currents allowing the gauge freedom
\begin{equation}
    J_{Au}^{(M)}=\frac{i}{4}\phi_u+\frac{i}{2}m_0\la e^{-\frac{i}{2}\phi}\Ga_A+\frac{i}{4}\pa_u\La^{(M)},
\end{equation}
\begin{equation}
    J_{Av}^{(M)}=\frac{i}{4}\phi_v+\frac{i}{2}m_0\la^{-1}e^{\frac{i}{2}\phi}\Ga_A-\frac{i}{4}\pa_v\La^{(M)},
\end{equation}
\begin{equation}
    J_{Bu}^{(M)}=-\frac{i}{4}\phi_u+\frac{i}{2}m_0\la e^{\frac{i}{2}\phi}\Ga_B+\frac{i}{4}\pa_u\La^{(M)},
\end{equation}
\begin{equation}
    J_{Bv}^{(M)}=-\frac{i}{4}\phi_v+\frac{i}{2}m_0\la^{-1}e^{-\frac{i}{2}\phi}\Ga_B-\frac{i}{4}\pa_v\La^{(M)}.
\end{equation} 

The charges and fluxes are given by
\begin{equation}
    Q_A^{(M)}=\frac{i}{4}\int_{-\infty}^{\infty}\left[\pa_t\phi+m_0\left(\la e^{-\frac{i}{2}\phi}-\la^{-1} e^{\frac{i}{2}\phi}\right)\Ga_A+\pa_x\La^{(M)}\right]dx,
\end{equation}
\begin{equation}
    Q_B^{(M)}=\frac{i}{4}\int_{-\infty}^{\infty}\left[-\pa_t\phi+m_0\left(\la e^{\frac{i}{2}\phi}-\la^{-1} e^{-\frac{i}{2}\phi}\right)\Ga_B+\pa_x\La^{(M)}\right]dx,
\end{equation}
\begin{equation}
    F_A^{(M)}=\frac{i}{4}\int_{-\infty}^{\infty}\left[\pa_R\phi+m_0\left(\la e^{-\frac{i}{2}\phi}+\la^{-1} e^{\frac{i}{2}\phi}\right)\Ga_A+\pa_t\La^{(M)}\right]dt,
\end{equation}
\begin{equation}
    F_B^{(M)}=\frac{i}{4}\int_{-\infty}^{\infty}\left[-\pa_R\phi+m_0\left(\la e^{\frac{i}{2}\phi}+\la^{-1} e^{-\frac{i}{2}\phi}\right)\Ga_B+\pa_t\La^{(M)}\right]dt.
\end{equation}

The Riccati equations for $\Ga_A$ are
\begin{equation}
    \pa_u\Ga_A=-\frac{i}{2}\pa_u\phi\Ga_A-\frac{i}{2}\la m_0\left(\Ga_A^2e^{-\frac{i}{2}\phi}-e^{\frac{i}{2}\phi}\right),
\end{equation}
\begin{equation}
    \pa_v\Ga_A=\frac{i}{2}\pa_v\phi\Ga_A-\frac{i}{2\la}m_0\left(e^{-\frac{i}{2}\phi}-\Ga_A^2e^{\frac{i}{2}\phi}\right).
\end{equation}
$\Ga_B$ is still related to $\Ga_A$ via
\begin{equation}
    \Ga_B(\phi)=\Ga_A(-\phi).
\end{equation}
They can be solved order by ordor from the Riccati equations. Then the charges and fluxes are expanded according to the expansion forms of $\Ga_i$. We only consider the first and second orders below.

\subsection{The first order}

(1) The gauge invariant charges and fluxes at the first order are
\begin{equation}
    \widetilde{\mathcal{Q}}_{-1}^{(M)}=-\frac{1}{2m_0}\int_{-\infty}^{\infty}\left(\pa_u^2\phi+m_0^2\sin\phi\right)dx=-\frac{1}{m_0}\int_{-\infty}^{\infty}\pa_x\left(\pa_u\phi\right)dx,
\end{equation}
\begin{equation}
    \widetilde{\mathcal{Q}}_{+1}^{(M)}=-\frac{1}{2m_0}\int_{-\infty}^{\infty}\left(\pa_v^2\phi+m_0^2\sin\phi\right)dx=-\frac{1}{m_0}\int_{-\infty}^{\infty}\pa_x\left(\pa_v\phi\right)dx,
\end{equation}
and
\begin{equation}
    \widetilde{\mathcal{F}}_{-1}^{(M)}=-\frac{1}{m_0}\int_{-\infty}^{\infty}\pa_t\left(\pa_u\phi\right)dt,
\end{equation}
\begin{equation}
    \widetilde{\mathcal{F}}_{+1}^{(M)}=-\frac{1}{m_0}\int_{-\infty}^{\infty}\pa_t\left(\pa_v\phi\right)dt.
\end{equation}
By inserting the kink solution, we find 
\begin{equation}
    \widetilde{\mathcal{F}}_{-1}^{(M)}=\widetilde{\mathcal{Q}}_{-1}^{(M)}=0, \quad \widetilde{\mathcal{F}}_{+1}^{(M)}=\widetilde{\mathcal{Q}}_{+1}^{(M)}=0.
\end{equation}

(2) The sums of $Q_{i,\pm1}$ and $F_{i,\pm1}$ are gauge dependent. The gauge prameter can be chosen by requiring the boundary condition of conservation. To be consistent with usual results, we choose the gauge 
\begin{equation}
    \La_{-1}^{(M)}=m_0v, \quad \La_{+1}^{(M)}=-m_0u.
\end{equation}
Then the gauge dependent charges are
\begin{equation}
    \mathcal{Q}_{-1}^{(M)}=\frac{i}{2m_0}\int_{-\infty}^{\infty}\left[\frac{1}{2}(\pa_u\phi)^2+m_0^2(1-\cos\phi)\right]dx,
\end{equation}
\begin{equation}
    \mathcal{Q}_{+1}^{(M)}=-\frac{i}{2m_0}\int_{-\infty}^{\infty}\left[\frac{1}{2}(\pa_v\phi)^2+m_0^2(1-\cos\phi)\right]dx.
\end{equation}
By inserting the kink solution, we have
\begin{equation}
    \mathcal{F}_{-1}^{(M)}=\frac{i}{2m_0}\int_{-\infty}^{\infty}\left[\frac{1}{2}(\pa_u\phi)^2+m_0^2(\cos\phi-1)\right]dt=\mathcal{Q}_{-1}^{(M)}=4ie^{-\th_0},
\end{equation}
\begin{equation}
    \mathcal{F}_{+1}^{(M)}=\frac{i}{2m_0}\int_{-\infty}^{\infty}\left[\frac{1}{2}(\pa_v\phi)^2+m_0^2(\cos\phi-1)\right]dt=\mathcal{Q}_{+1}^{(M)}=-4ie^{\th_0}.
\end{equation}
As known, the combinations of the combined charges are the usual energy and momentum of the soliton:
\begin{equation}
    E^{(M)}=-im_0\left(\mathcal{Q}_{-1}^{(M)}-\mathcal{Q}_{+1}^{(M)}\right)=8m_0\cosh\th_0,
\end{equation} 
\begin{equation}
    P^{(M)}=-im_0\left(\mathcal{Q}_{-1}^{(M)}+\mathcal{Q}_{+1}^{(M)}\right)=-8m_0\sinh\th_0.
\end{equation}
So the fluxes of the energy and momentum are those of the soliton.

\subsection{The second order}

(1) The gauge invariant charges and fluxes at second order are
\begin{equation}
    \widetilde{\mathcal{Q}}_{-2}^{(M)}=\frac{i}{2m_0^2}\int_{-\infty}^{\infty}\left(\pa_u^3\phi+m_0^2\cos\phi\pa_u\phi\right)dx=\frac{i}{m_0^2}\int_{-\infty}^{\infty}\pa_x\left(\pa_u^2\phi\right)dx,
\end{equation}
\begin{equation}
    \widetilde{\mathcal{Q}}_{+2}^{(M)}=-\frac{i}{2m_0^2}\int_{-\infty}^{\infty}\left(\pa_v^3\phi+m_0^2\cos\phi\pa_v\phi\right)dx=-\frac{i}{m_0^2}\int_{-\infty}^{\infty}\pa_x\left(\pa_v^2\phi\right)dx,
\end{equation}

With the kink solution, we can find that the charges and fluxes are all zero
\begin{equation}
    \widetilde{\mathcal{F}}_{-2}^{(M)}=\frac{i}{m_0^2}\int_{-\infty}^{\infty}\pa_t\left(\pa_u^2\phi\right)dt=\widetilde{\mathcal{Q}}_{-2}^{(M)}=0,
\end{equation}
\begin{equation}
    \widetilde{\mathcal{F}}_{+2}^{(M)}=-\frac{i}{m_0^2}\int_{-\infty}^{\infty}\pa_t\left(\pa_v^2\phi\right)dt=\widetilde{\mathcal{Q}}_{+2}^{(M)}=0.
\end{equation}

(2) The gauge dependent charges are
\begin{equation}
    \mathcal{Q}_{-2}^{(M)}=-\frac{1}{2m_0^2}\int_{-\infty}^{\infty}\pa_u\phi\left(\pa_u^2\phi+m_0^2\sin\phi\right)dx=-\frac{1}{2m_0^2}\int_{-\infty}^{\infty}\pa_x\left(\pa_u\phi\right)^2dx,
\end{equation}
\begin{equation}
    \mathcal{Q}_{+2}^{(M)}=-\frac{1}{2m_0^2}\int_{-\infty}^{\infty}\pa_v\phi\left(\pa_v^2\phi+m_0^2\sin\phi\right)dx=-\frac{1}{2m_0^2}\int_{-\infty}^{\infty}\pa_x\left(\pa_v\phi\right)^2dx.
\end{equation}

The charges and fluxes are also zero
\begin{equation}
    \mathcal{F}_{-2}^{(M)}=-\frac{1}{2m_0^2}\int_{-\infty}^{\infty}\pa_t\left(\pa_u\phi\right)^2dt=\mathcal{Q}_{-2}^{(M)}=0,
\end{equation}
\begin{equation}
    \mathcal{F}_{+2}^{(M)}=-\frac{1}{2m_0^2}\int_{-\infty}^{\infty}\pa_t\left(\pa_v\phi\right)^2dt=\mathcal{Q}_{+2}^{(M)}=0.
\end{equation}
In summary, the fluxes of charges through every point are always equal to the conserved charges in Minkosksi spacetime, which may be zero.

\bibliographystyle{JHEP}
\bibliography{b}

\end{document}